\documentclass[reprint,nofootinbib,superscriptaddress,amsmath,amssymb,aps,prd]{revtex4-1}
\usepackage{amsmath,mathrsfs,amsbsy,color,graphicx,bm,amsthm,amsfonts}
\usepackage{bbm}
\usepackage{times}%默认字体为New Times
\usepackage{units}%排版用的
\usepackage{dcolumn}%表格中对齐十进制数
\usepackage{graphicx}%图片插入\right) 
\usepackage{epsfig}
\usepackage{epstopdf}
\usepackage[colorlinks,linkcolor=red,anchorcolor=green,citecolor=blue,CJKbookmarks=True]{hyperref}
\DeclareMathSymbol{\shortminus}{\mathbin}{AMSa}{"39}
\usepackage{mathrsfs}% Align table columns on decimal point
\usepackage{braket}%狄拉克符号
\usepackage{amssymb}%AMS数学符号扩展库
\usepackage{txfonts}%Times字体
\usepackage{float}%强制浮动体放置
\usepackage{enumitem}%提供高度可定制的列表
\usepackage{multirow}%创建复杂表格
\usepackage{orcidlink}
\begin{document}

%\title{Entanglement degradation  in effective quantum gravity}
\title{Can an energy gap difference optimize directional quantum steering harvesting near a BTZ black hole?}
\author{Xiaobao Liu\orcidlink{0000-0001-6001-535X}}
\email[]{xiaobaoliu@hotmail.com} 
\affiliation{Department of Physics and Electrical Engineering, Liupanshui Normal University, Liupanshui 553004, Guizhou, China}

\author{Wentao Liu\orcidlink{0009-0008-9257-8155}}
\email[]{wentaoliu@hunnu.edu.cn} 
\affiliation{Lanzhou Center for Theoretical Physics, Key Laboratory of Theoretical Physics of Gansu Province, Key Laboratory of Quantum Theory and Applications of MoE, Gansu Provincial Research Center for Basic Disciplines of Quantum Physics, Lanzhou University, Lanzhou 730000, China}

\author{Shu-Min Wu\orcidlink{0000-0001-7392-1327}}
\email[]{smwu@lnnu.edu.cn (corresponding author)} 
\affiliation{Department of Physics, Liaoning Normal University, Dalian 116029, China}
% \baselineskip=0.65 cm
%\vspace*{0.2cm}

\begin{abstract}
We investigate the directional quantum steering harvesting by two
non-identical Unruh-DeWitt detectors outside a
standard nonrotating BTZ black hole. 
We assume that these detectors are located at different radial positions and interact locally with a conformally coupled massless scalar field in the Hartle-Hawking state, with Bob's energy gap no
smaller than Alice's. We find that the energy gap
difference affects the steering in two directions
differently: increasing it suppresses the steering from
Bob to Alice ($B\to A$), whereas an appropriate
difference enhances the steering from Alice to Bob
($A\to B$). A suitable energy gap difference also
extends the harvesting-achievable separation range
for $A\to B$ steering while narrowing the corresponding
range for $B\to A$ steering. In addition, the steering in both directions vanishes at sufficiently large detector separations
or energy gaps. Nevertheless, an appropriate energy
gap difference can activate the $A\to B$ steering in
parameter regimes where equal-gap detectors cannot
harvest it. Furthermore, we show that for suitable unequal gaps, a finite steering asymmetry can persist even in the asymptotic
zero-temperature regime. Our results establish the energy gap difference as an effective control parameter for selectively manipulating directional quantum steering in curved spacetime, providing a new perspective on relativistic quantum correlation harvesting.
\end{abstract}

\vspace*{0.5cm}

 \maketitle

\section{Introduction}
\label{sec:introduction}
Einstein-Podolsky-Rosen (EPR) steering is a fundamental form of quantum correlation that characterizes the ability of an observer to remotely influence the state of another through local measurements \cite{Wiseman2007,Uola2020}. 
Originating in the EPR paradox and Schr\"odinger's response to it, steering was subsequently formulated as an operationally distinct form of quantum correlation \cite{Schrodinger1935,Schrodinger1936}, which occupies an intermediate position between entanglement and Bell nonlocality. A distinctive feature of quantum steering is its intrinsic directional asymmetry: the ability of one observer to steer another does not necessarily imply the reverse. In particular, this asymmetry can manifest itself as one-way steering, in which quantum steering is detectable in only one direction, while absent in the opposite direction \cite{Bowles2014,Wollmann2016,Sekatski2023,Huang2024}. 
Such directional properties highlight the sensitivity of quantum steering to imbalances in local environments and measurement settings, making it a useful probe of asymmetric quantum correlations. Beyond its fundamental significance, quantum steering has attracted growing interest as a resource for one-sided device-independent quantum-information protocols, including quantum communication \cite{Fan2022,Roy2026,Arslan2026,LiuSatellite2026}, quantum metrology \cite{Lee2023}, and quantum networks \cite{Li2025,BahetiSarkar2026,SarkarNetwork2026}.

Relativistic quantum information investigates how
relativistic motion and spacetime geometry affect quantum
correlations and information-processing
tasks, while also exploring how quantum information can be used to probe spacetime structure and explore gravitational-matter interactions~\cite{FuentesSchuller2005,Liu2025Entanglement,Pan2008,Wu2023OAM,Wu2023Teleportation,MartinMartinez2010,LiWu2024,Elghaayda2024,Basak2023,Ali2024,Liu2024QFI,Wu2025GaussianSteering,Adesso2007,Wu2025Dilaton,Harikrishnan2022,Mi2025Bell,Wang2024Uncertainty,Xiong2026,Mi2024EntangledFraction,Camblong2024,Li2022Quantumness,Belfiglio2025,Wu2023DeSitter,Du2024BasisCoherence,Liu2024Unruh,Zhang2024UDW,Li2025Tetrapartite,GonzalezRaya2024,Ciliberto2024,Liu2024Kappa,Barman2025,Liu2025Battery,Liu2025Scrambling,Liu2016Coherence,Xiao2026,Agullo2024,Belgiorno2020Master,Cheng2026,Hu2019,Belgiorno2020BEC,Liu2025Dirac,Zheng2025,Tallent2025,Gooding2020,Soda2022}.
In quantum field theory, the vacuum contains nontrivial
correlations that can be accessed through local interactions
with initially uncorrelated probes~\cite{Summers1985}.
The Unruh-DeWitt detector model provides an operational
framework for studying this process, with localized
two-level systems coupled to a quantum field along
prescribed worldlines~\cite{Unruh1976}.
Such interactions can transfer field entanglement to the
detectors, even when their interaction regions are
spacelike separated, giving rise to entanglement
harvesting~\cite{Reznik2003,Pozas2015,LiuZH2021,Izquierdo2025,Foo2021,Ji2024,Tang2026,Tian2026BEC,Dubey2025,Wang2025Horizon,Henderson2019,Lin2024,Caribe2023,MartinMartinez2016}. However, steering harvesting introduces a further question: whether the correlations acquired by the detectors allow steering in both directions, and how the two
directions respond to changes in the detector parameters
and their environments. To date, quantum steering has been investigated in several relativistic settings~\cite{Wu2024GW,Wunonidentical202501,
Wunonidentical202502,Wunonidentical202503,Liusy2026}. In addition,
the detector energy gaps provide a means of controlling
this process by determining the spectral response to
the field. In particular, unequal energy gaps modify
both the local excitation probabilities and the nonlocal
correlations acquired by the detectors~\cite{Hu2022,
Liu2023Boundary,Wu2026Tripartite,Quan2026}, thereby
influencing steering harvesting in the two directions. In this context,
the standard Ba\~nados-Teitelboim-Zanelli (BTZ) black
hole provides a tractable gravitational background
for examining this energy-gap-dependent control~\cite{Banados1992,BTZ1993,Carlip1995}.
Previous studies of correlation harvesting in black hole
spacetimes have shown that gravitational redshift and
Hawking-induced thermal effects modify local detector
responses and harvested correlations~\cite{Henderson2018CQG,
Bueley2022,Robbins2022Rotating,Liu2025JHEP}.
In the BTZ geometry, the influence of unequal energy
gaps must therefore be considered together with the
radial dependence of the detector responses.
This raises the question of how the energy gap difference
changes the strength and separation range of steering
harvesting in each direction, and whether the resulting
directional asymmetry can persist as the local KMS
temperatures approach zero.

In this work, we investigate directional quantum steering harvesting by two non-identical Unruh-DeWitt detectors outside a standard nonrotating BTZ black hole. The detectors
are static along the same radial line, with Alice closer to the horizon and Bob's energy gap not smaller than Alice's. Within this framework, we evaluate the harvested quantum steering and its directional asymmetry, and systematically examine their dependence
on detector separation, radial position, energy gap, and energy gap difference. We find that increasing the energy gap difference suppresses the $B\to A$ steering, whereas a suitable difference enhances the $A\to B$ steering and extends its harvesting-achievable
separation range. It can also activate $A\to B$ steering in parameter regimes where equal-gap detectors cannot harvest it. Moreover, near the horizon, the steering harvesting in both directions is strongly suppressed. As the detectors move away from the horizon and the local KMS temperatures tend to zero, a finite asymmetry can persist for suitable unequal gaps. These results demonstrate that the energy gap difference provides an internal control parameter for manipulating directional quantum steering and optimizing its asymmetry in curved spacetime.

The remainder of this paper is organized as follows. In Section \ref{sec:steering}, we introduce the
quantification of quantum steering for a two-qubit X state. Section \ref{sec:detectors} presents the non-identical Unruh-DeWitt detector model in a standard BTZ spacetime. In Section \ref{sec:results}, we analyze the dependence of quantum steering harvesting and its directional asymmetry between two detectors on detector separation, radial position, and energy gap and energy gap difference. Finally, Section \ref{sec:conclusions} summarizes the results and discusses possible extensions.

We use natural units $\hbar=c=k_{\mathrm B}=1$ throughout.

\section{Quantification of quantum steering for X states}
\label{sec:steering}
Quantum steering is a type of quantum correlation
between entanglement and Bell nonlocality. It has been shown that quantum steering can be detected indirectly by quantum entanglement \cite{Das2019}. In this work, we consider a two-qubit state shared by Alice and Bob. In the ordered basis $\{|0_A0_B\rangle,|0_A1_B\rangle,|1_A0_B\rangle,|1_A1_B\rangle\}$, its density matrix is assumed to take the X-state form
\begin{equation}
\rho_{AB}=
\begin{pmatrix}
\rho_{11} & 0 & 0 & \rho_{14} \\
0 & \rho_{22} & \rho_{23} & 0 \\
0 & \rho_{23}^{*} & \rho_{33} & 0 \\
\rho_{14}^{*} & 0 & 0 & \rho_{44}
\end{pmatrix},
\label{eq:Xstate}
\end{equation}
where $\rho_{AB}$ is positive semidefinite,
$\rho_{ji}=\rho_{ij}^{*}$, and $\sum_i\rho_{ii}=1$.
The entanglement of this state can be quantified by the
concurrence~\cite{Rafsanjani2012}, which for an X state is given by
\begin{equation}
\begin{aligned}
\mathcal{C}(\rho_{AB})=2\max\Bigl\{0,\,
|\rho_{14}|-\sqrt{\rho_{22}\rho_{33}},|\rho_{23}|-\sqrt{\rho_{11}\rho_{44}}\Bigr\}.
\end{aligned}
\label{eq:concurrence}
\end{equation}
For the two-qubit X state $\rho_{AB}$ shared by Alice and Bob, the steering from Bob to Alice can be certified if the auxiliary state $\varsigma_{AB}$ is entangled \cite{Das2019}. The auxiliary state is defined as
\begin{equation}
\varsigma_{AB}=\frac{\sqrt{3}}{3}\rho_{AB}
+\frac{3-\sqrt{3}}{3}\left(\rho_A\otimes\frac{\mathbb{I}}{2}\right),
\label{eq:varsigmaAB}
\end{equation}
where $\rho_A=\operatorname{Tr}_B[\rho_{AB}]$ is the reduced density matrix of Alice and $\mathbb{I}$ denotes the single-qubit identity operator.
Substituting
Eq.~\eqref{eq:Xstate} into Eq.~\eqref{eq:varsigmaAB}, the density matrix $\varsigma^X_{AB}$ can be represented as
\begin{equation}
\varsigma^X_{AB}=\begin{pmatrix}
\frac{\sqrt{3}}{3}\rho_{11}+e & 0 & 0 & \frac{\sqrt{3}}{3}\rho_{14} \\
0 & \frac{\sqrt{3}}{3}\rho_{22}+e & \frac{\sqrt{3}}{3}\rho_{23} & 0 \\
0 & \frac{\sqrt{3}}{3}\rho_{32} & \frac{\sqrt{3}}{3}\rho_{33}+g & 0 \\
\frac{\sqrt{3}}{3}\rho_{41} & 0 & 0 & \frac{\sqrt{3}}{3}\rho_{44}+g
\end{pmatrix},
\label{eq:varsigmaABmatrix}
\end{equation}
with
\begin{equation}
e=\frac{3-\sqrt{3}}{6}(\rho_{11}+\rho_{22}),\qquad
g=\frac{3-\sqrt{3}}{6}(\rho_{33}+\rho_{44}).
\label{eq:eg}
\end{equation}
Since $\varsigma_{AB}$ retains the X-state structure, its entanglement can be determined analytically using the concurrence in Eq.~\eqref{eq:concurrence}. Thus, $B\to A$ steering is certified if at least one of the following inequalities is satisfied:
\begin{equation}
|\rho_{14}|>\sqrt{Q_a-Q_b},
\quad \text{or} \quad
|\rho_{23}|>\sqrt{Q_c-Q_b},
\label{eq:cond23}
\end{equation}
where
\begin{align}
Q_a={}&\frac{2-\sqrt{3}}{2}\rho_{11}\rho_{44}
+\frac{2+\sqrt{3}}{2}\rho_{22}\rho_{33}
\nonumber\\
&+\frac{1}{4}(\rho_{11}+\rho_{44})(\rho_{22}+\rho_{33}),
\nonumber\\
Q_b={}&\frac{1}{4}(\rho_{11}-\rho_{44})(\rho_{22}-\rho_{33}),
\nonumber\\
Q_c={}&\frac{2+\sqrt{3}}{2}\rho_{11}\rho_{44}
+\frac{2-\sqrt{3}}{2}\rho_{22}\rho_{33}
\nonumber\\
&+\frac{1}{4}(\rho_{11}+\rho_{44})(\rho_{22}+\rho_{33}).
\label{eq:Qabc}
\end{align}
Similarly, steering from Alice to Bob ($A\to B$) can be characterized by introducing the auxiliary state
\begin{equation}
\varsigma_{BA}=\frac{\sqrt{3}}{3}\rho_{AB}
+\frac{3-\sqrt{3}}{3}\left(\frac{\mathbb{I}}{2}\otimes\rho_B\right),
\label{eq:varsigmaBA}
\end{equation}
where $\rho_B=\operatorname{Tr}_A[\rho_{AB}]$ is the reduced state of Bob. The corresponding sufficient condition for $A\to B$ steering is satisfied if at least one of the following inequalities holds:
\begin{equation}
|\rho_{14}|>\sqrt{Q_a+Q_b},
\quad\text{or}\quad
|\rho_{23}|>\sqrt{Q_c+Q_b}.
\label{eq:condAB}
\end{equation}

Accordingly, based on the above inequalities, we quantify the steerability in the two directions as follows:
\begin{equation}
S^{B\to A}=\max\Bigl\{0,\,
|\rho_{14}|-\sqrt{Q_a-Q_b},|\rho_{23}|-\sqrt{Q_c-Q_b}\Bigr\},
\label{eq:SBA}
\end{equation}
and
\begin{equation}
S^{A\to B}=\max\Bigl\{0,\,
|\rho_{14}|-\sqrt{Q_a+Q_b},
|\rho_{23}|-\sqrt{Q_c+Q_b}\Bigr\}.
\label{eq:SAB}
\end{equation}
Note that the explicit dependence of $S^{B\to A}$ in Eq.~\eqref{eq:SBA} and $S^{A\to B}$ in Eq.~\eqref{eq:SAB} on different combinations of matrix elements highlights the intrinsically directional nature of quantum steering, which is particularly relevant in relativistic and gravitational settings.

\section{Non-identical Unruh-DeWitt Detectors in BTZ Spacetime}
\label{sec:detectors}
In this section, we are interested in the non-identical Unruh-DeWitt detector, which is a simplified model of a two-level atom with an energy gap $\Omega$ between its ground and excited states. Let us prepare two pointlike Unruh-DeWitt detectors, labeled by Alice and Bob, interacting locally with a conformally coupled massless scalar field in vacuum in the BTZ spacetime. The BTZ spacetime~\cite{Banados1992,BTZ1993,Carlip1995} is a $(2+1)$-dimensional black hole spacetime with a negative cosmological constant $\Lambda=-1/\ell^2$, where $\ell$ is the AdS length determining the negative curvature of the spacetime. Its line-element in static coordinates is given by
\begin{align}
ds^2=-\left(\frac{r^2-r_h^2}{\ell^2}\right)\,dt^2+\left(\frac{\ell^2}{r^2-r_h^2}\right)dr^2+r^2d\phi^2,
\label{eq:line}
\end{align}
with $t\in\mathbb{R}$, $r\in(0,\infty)$, and $\phi\in[0,2\pi)$. The event horizon of the BTZ black hole is the $r_h:=\ell\sqrt M$, where $M$ is the black hole mass. 

\begin{figure*}[t]
    \centering
    \includegraphics[width=0.825\textwidth]{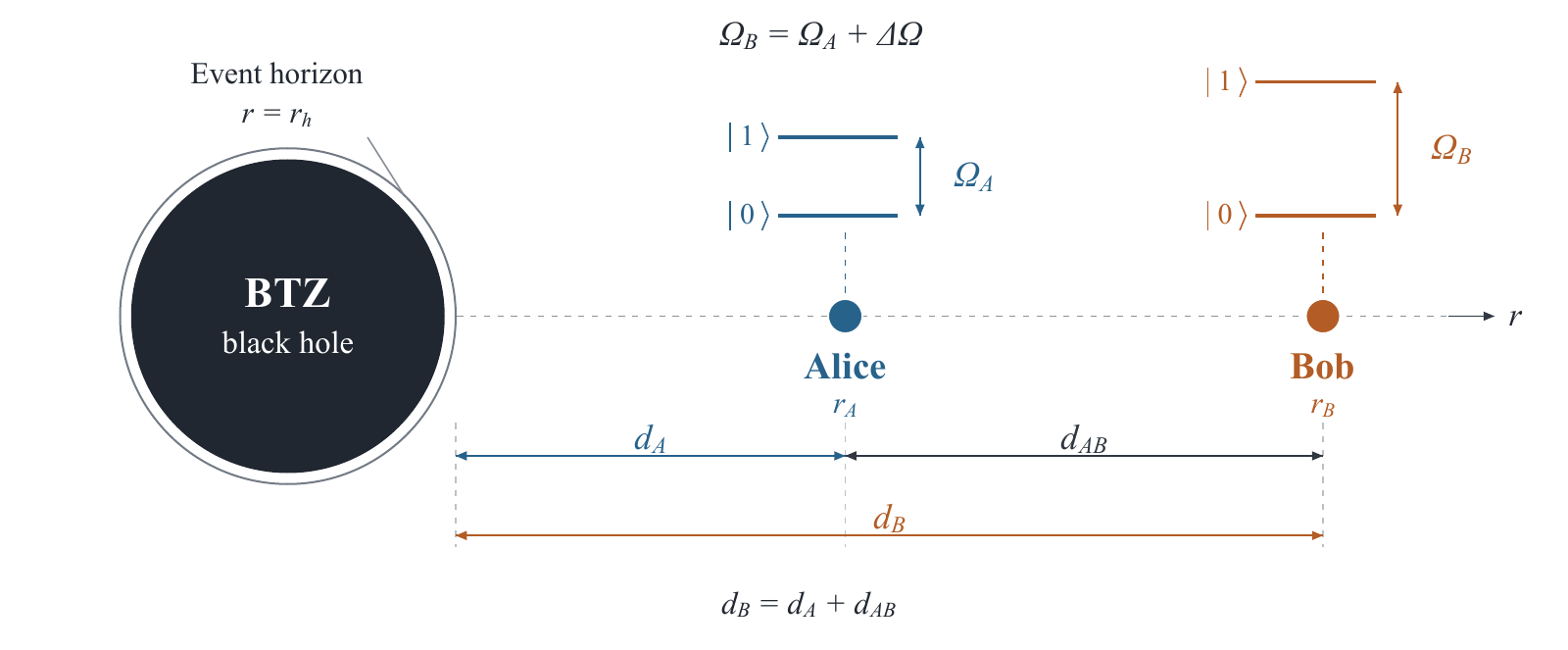}
    \hfill
    \caption{ Schematic diagram of two non-identical Unruh-DeWitt detectors in an asymmetric quantum steering harvesting
device. The detectors are arranged on the same side of the black hole, with detector Bob assumed to have an energy gap greater than or equal to that of detector Alice.}
    \label{fig1}
\end{figure*}

We will examine quantum steering between two detectors in
terms of their proper distance. The detectors lie along the same radial direction, with
$r_2>r_1>r_h$. To specify the detector positions, we use
the proper radial distance, $d(r_1,r_2)$, between two spacetime points $(t,r_1,\phi)$ and $(t,r_2,\phi)$ given by
\begin{equation}
d(r_1,r_2)=\ell\ln\!\left[
\frac{r_2+\sqrt{r_2^2-r_h^2}}
{r_1+\sqrt{r_1^2-r_h^2}}\right].
\label{eq:properdistance}
\end{equation}
As shown in Fig.~\ref{fig1}, we consider two detectors Alice and Bob, labeled by A and B, respectively. Suppose the case where the detector Alice is close to the event horizon, i.e., $r_B>r_A>r_h$, and fix the proper
separation between the detectors $d_{AB}:=d(r_A,r_B)$. For simplicity, the proper distances from the
horizon to Alice and Bob are denoted by $d_D:=d(r_h,r_D)$, with $D\in\{A, B\}$. 

The Hawking temperature of a BTZ black hole is known to be $T_H=r_h/(2\pi\ell^2)$, and the local
Kubo-Martin-Schwinger temperature $T_D$ at the radial position $r_D$ is given by~\cite{Bueley2022}
\begin{equation}
T_D=\frac{T_H}{\gamma_D},
\label{eq:Tj}
\end{equation}
where 
\begin{equation}
\gamma_D=\frac{\sqrt{r_D^2-r_h^2}}{\ell}\;\;\;\;(r_D\geq r_h),
\label{eq:Tj}
\end{equation}
is the redshift factor. For $r_B>r_A>r_h$, the redshift factors for Alice and Bob can be expressed in terms of proper distances as
\begin{align}
\gamma_A=\frac{r_h}{\ell}\sinh\!\left(\frac{d_A}{\ell}\right),
\qquad
\gamma_B=\frac{r_h}{\ell}\sinh\!\left(\frac{d_A+d_{AB}}{\ell}\right).
\label{eq:gammaB}
\end{align}
Since $r_A<r_B$, detector $A$ experiences a higher local temperature.
Thus, even when the two detectors have equal energy gaps, they experience different local environments.

We now choose the Hartle-Hawking vacuum $|0_{\mathrm H}\rangle$, and then
a conformally coupled scalar field $\hat{\phi}(x)$ has a Wightman function 
 $W_{\mathrm{BTZ}}(x,x'):=\langle0_{\mathrm H}|\hat{\phi}(x)\hat{\phi}(x')|0_{\mathrm H}\rangle$. It can be constructed by the sum of images over the Wightman function for AdS$_3$, $W_{\mathrm{AdS}_3}(x,x')$~\cite{Lifschytz1994}, 
\begin{align}
W_{\mathrm{BTZ}}(x,x')
&=\sum_{n=-\infty}^{\infty}W_{\mathrm{AdS}_3}(x,\Gamma^nx')\nonumber\\
&=\frac{1}{4\pi\sqrt2\,\ell}
\sum_{n=-\infty}^{\infty}
\left[\frac{1}{\sqrt{\sigma_{\epsilon,n}}}
-\frac{\zeta}{\sqrt{\sigma_{\epsilon,n}+2}}\right],
\label{eq:WBTZ}
\end{align}
where $\Gamma:(t,r,\phi)\mapsto(t,r,\phi+2\pi)$ represents the identification of a point \(\mathbf{x}\) in AdS$_3$ spacetime, and
\begin{equation}
\begin{aligned}
\sigma_{\epsilon,n}={}&\frac{rr'}{r_h^2}
\cosh\!\left[\frac{r_h}{\ell}(\Delta\phi-2\pi n)\right]-1\\
&-\frac{\sqrt{(r^2-r_h^2)(r'^2-r_h^2)}}{r_h^2}
\cosh\!\left(\frac{r_h\Delta t}{\ell^2}-\mathrm{i}\epsilon\right).
\end{aligned}
\label{eq:sigma}
\end{equation}
Here, $\Delta t:=t-t'$, $\Delta\phi:=\phi-\phi'$, and
$\epsilon\to0^+$. Note that the term $n=0$ in the image sum is the AdS-Rindler contribution~\cite{Henderson2020,Campos2021,Robbins2022}, which corresponds to a uniformly accelerating detector in the AdS$_3$-like spacetime~\cite{Jennings2010}. The remaining image terms $(n\neq0)$ account for the BTZ terms, which yield the black hole contribution. 
The choices $\zeta=-1,0,1$ correspond to the Neumann, transparent, and Dirichlet boundary conditions, respectively. 
In this paper, we set $\zeta=1$, i.e., the Dirichlet boundary conditions. We have verified that the qualitative features of quantum steering under Dirichlet boundary conditions are also present under other boundary conditions $(\zeta=-1,0)$. 
\iffalse In addition, the $n=0$ term in Eq.~\eqref{eq:WBTZ} is called the AdS-Rindler term~\cite{Henderson2020,Campos2021,Robbins2022}, which corresponds to a uniformly accelerating detector in the AdS$_3$-like spacetime~\cite{Jennings2010}. The remaining image terms $(n\neq0)$ account for the BTZ terms, which contribute to the black hole structure.\fi

We model the light–matter interaction~\cite{Funai2019} using two UDW detectors, each with its own proper time $\tau_D$ (with $D\in\{A,B\}$), interacting with the local quantum field $\hat{\phi}[x]$ through the interaction Hamiltonian in the interaction picture
\begin{equation}
H_D(\tau_D)=\lambda_D\chi_D(\tau_D)
\hat{\mu}_D(\tau_D)
\otimes\hat{\phi}[x_D(\tau_D)],
\label{eq:HD}
\end{equation}
where $\lambda_D\ll 1$ denotes the field-detector coupling constant, and $\chi_D(\tau_D)=\exp\!\left[-\tau_D^2/(2\sigma_D^2)\right]$ represents the Gaussian switching function. The parameter $\sigma_D$ characterizes the temporal width of the detector-field interaction. The spacetime trajectory of the detector is denoted by $x_D(\tau)$, parameterized by its proper time $\tau$. 
In this paper, we assume that the two detectors have identical coupling strengths, i.e., $\lambda_A=\lambda_B=\lambda$, and identical switching widths, i.e., $\sigma_A=\sigma_B=\sigma$. The operator $\hat{\mu}_D(\tau_D)$, known as the monopole moment operator, governs the internal dynamics of the detector and is given by
\begin{equation}
\hat{\mu}_D(\tau_D)=|1_D\rangle\langle0_D|e^{\mathrm{i}\Omega_D\tau_D}
+|0_D\rangle\langle1_D|e^{-\mathrm{i}\Omega_D\tau_D},
\label{eq:mu}
\end{equation}
where $|1_D\rangle$ and $|0_D\rangle$ denote the excited and ground states of detector-$D$, respectively, and $\Omega_D$ is the energy gap between these two states.

Initially, the two detectors are uncorrelated and in their ground states $|0_A0_B\rangle$, 
and the field is in the Hartle-Hawking vacuum state $|0_{\mathrm H}\rangle$. Therefore,
the initial composite state of the detectors and the field can be written as $|\Psi_i\rangle=|0_A0_B\rangle\otimes|0_{\mathrm H}\rangle$. With the help of Eq.~\eqref{eq:HD}, the time evolution of the quantum system can be written as
\begin{equation}
|\Psi_f\rangle = \mathcal{T} \exp \left[ -\mathrm{i} \int_{\mathbb{R}} \mathrm{d}t \left( \frac{\mathrm{d}\tau_A}{\mathrm{d}t} H_A(\tau_A) + \frac{\mathrm{d}\tau_B}{\mathrm{d}t} H_B(\tau_B) \right) \right] |\Psi_i\rangle,
\label{eq:final}
\end{equation}
where $\mathcal T_t$ denotes the time ordering in the coordinate time $t$ with respect to which the vacuum state of the field is defined. 
Using perturbation theory, the reduced density matrix of the detectors, $\rho_{AB}=\operatorname{Tr}_{\hat{\phi}}[|\Psi_f\rangle\langle\Psi_f|]$, can be obtained to second order in $\lambda$ by tracing over the field's degrees of freedom. In the basis $\{|0_A0_B\rangle,|0_A1_B\rangle,|1_A0_B\rangle,|1_A1_B\rangle\}$, it reads~\cite{Alexander2019}
\begin{align}
\rho_{AB}=\begin{pmatrix}
1-P_A-P_B&0&0&{\cal M}^*\\
0&P_B&C&0\\
0&C^*&P_A&0\\
{\cal M}&0&0&0
\end{pmatrix}
+\mathcal O(\lambda^4),
\label{eq:detectorstate}
\end{align}
where 
\begin{align}
   P_D={}\lambda^2\int_{\mathbb R}d\tau_D
\int_{\mathbb R}d\tau_D'\,
&\chi_D(\tau_D)\chi_D(\tau_D')e^{-\mathrm{i}\Omega_D(\tau_D-\tau_D')}\nonumber\\
&\times 
W_{\mathrm{BTZ}}[x_D(\tau_D),x_D(\tau_D')],
\label{eq:Ldd} 
\end{align}
is the detector's transition probability, 
and 
\begin{align}
C=\lambda^2&\int_{\mathbb R}d\tau_A
\int_{\mathbb R}d\tau_B\,
\chi_A(\tau_A)\chi_B(\tau_B)e^{-\mathrm{i}(\Omega_A\tau_A-\Omega_B\tau_B)}\nonumber\\
&\times 
W_{\mathrm{BTZ}}[x_A(\tau_A),x_B(\tau_B)],\nonumber\\
{\cal M}=-\lambda^2&\int_{\mathbb R}d\tau_A
\int_{\mathbb R}d\tau_B\,
\chi_A(\tau_A)\chi_B(\tau_B)
e^{\mathrm{i}(\Omega_A\tau_A+\Omega_B\tau_B)}\nonumber\\
&\times\Bigl\{
\Theta[t(\tau_A)-t(\tau_B)]W_{\mathrm{BTZ}}[x_A(\tau_A),x_B(\tau_B)]\nonumber\\
&+\Theta[t(\tau_B)-t(\tau_A)]W_{\mathrm{BTZ}}[x_B(\tau_B),x_A(\tau_A)]
\Bigr\},
\label{eq:C+M}
\end{align}
are the correlation terms with $\Theta(t)$ being the Heaviside function. 
The off-diagonal terms $C$ and $\cal{M}$ encode nonlocal correlations induced by the field that depend on both trajectories. 

In our model, we consider non-identical detectors with different energy gaps. Without loss of generality, we assume that the detector Alice possesses a comparatively smaller energy gap than the detector Bob, i.e., $\Delta\Omega=\Omega_B-\Omega_A\geq0$ throughout this paper. 
We consider the two static detectors in the BTZ background located on the same axis originating from the black hole center (i.e., $\Delta\phi=0$). Assuming that both detectors are switched on simultaneously, we can reduce the double integrals for the correlation term $C$ in Eq.~\eqref{eq:C+M} to a single integral using suitable coordinate transformations and the corresponding Jacobians by an appropriate change of variables, yielding
\begin{flalign}
C=&2K\sum_{n=-\infty}^{\infty}
\operatorname{Re}\int_0^\infty dx\,
e^{-ax^2-\mathrm{i}\beta x}\nonumber\\
&\times\left(\frac{1}{\sqrt{\cosh\chi_{AB,n}^--\cosh x}}
-\frac{\zeta}{\sqrt{\cosh\chi_{AB,n}^+-\cosh x}}\right),
\label{eq:Csingle}
\end{flalign}
where
\begin{align}
&a:=\frac{\gamma_A^2\gamma_B^2}{2\sigma^2(\gamma_A^2+\gamma_B^2)}
\frac{\ell^4}{r_h^2},\nonumber\\
&\beta:=\frac{\gamma_A\gamma_B[(\gamma_A+\gamma_B)\Omega_A+\gamma_A\Delta\Omega]}
{\gamma_A^2+\gamma_B^2}\frac{\ell^2}{r_h},\nonumber\\
&K:=\frac{\lambda^2\sigma}{4\sqrt\pi}
\sqrt{\frac{\gamma_A\gamma_B}{\gamma_A^2+\gamma_B^2}}
\exp\!\left[-\frac{\sigma^2\left[(\gamma_A-\gamma_B)\Omega_A-\gamma_B\Delta\Omega\right]^2}
{2(\gamma_A^2+\gamma_B^2)}\right],\nonumber\\
&\chi_{AB,n}^{\pm}:=\operatorname{arccosh}\!\Biggl[
\frac{r_h^2}{\ell^2\gamma_A\gamma_{B}}
\left(\frac{r_Ar_{B}}{r_h^2}
\cosh\frac{2\pi nr_h}{\ell}\pm1\right)\Biggr].
\label{eq:Cparameters}
\end{align}
Moreover, the transition probabilities $P_A$ and $P_B$ take the form
\begin{align}
P_D={}&\frac{\lambda^2\sigma^2}{2}
\int_{\mathbb R}dx\,
\frac{e^{-\sigma^2(x-\Omega_D)^2}}{e^{x/T_D}+1} \nonumber\\
&-\frac{\zeta\lambda^2\sigma}{2\sqrt{2\pi}}
\operatorname{Re}\int_0^\infty dx\,
\frac{e^{-a_Dx^2-\mathrm{i}\beta_Dx}}
{\sqrt{\cosh\chi_{D,0}^+-\cosh(x-\mathrm{i}\epsilon)}} \nonumber\\
&+\frac{\lambda^2\sigma}{\sqrt{2\pi}}
\sum_{n=1}^{\infty}\operatorname{Re}\int_0^\infty dx\,
e^{-a_Dx^2-\mathrm{i}\beta_Dx} \nonumber\\
&\;\;\times\left(\frac{1}{\sqrt{\cosh\chi_{D,n}^--\cosh x}}
-\frac{\zeta}{\sqrt{\cosh\chi_{D,n}^+-\cosh x}}\right),
\label{eq:PDsingle}
\end{align}
where $T_{\mathrm{D}} = r_{\mathrm{h}}/(2\pi\ell^2\gamma_{\mathrm{D}})$ is the local temperature at \(r = r_{\mathrm{D}}\) and 
\begin{align}
&a_D=\frac{\ell^4\gamma_D^2}{4\sigma^2r_h^2},\qquad\beta_D=\frac{\ell^2\gamma_D\Omega_D}{r_h},\nonumber\\
&\chi_{D,n}^{\pm}=\operatorname{arccosh}\!\Biggl[
\frac{r_h^2}{\ell^2\gamma_D^2}
\left(\frac{r_D^2}{r_h^2}
\cosh\frac{2\pi nr_h}{\ell}\pm1\right)\Biggr].
\label{eq:PDparameters}
\end{align}
The first two terms in Eq.~\eqref{eq:PDsingle}, arising from the image $n=0$, are the so-called AdS-Rindler terms, while the last term $(n\neq0)$  is known as the BTZ term.
Similarly, the explicit form of the matrix element $\cal{M}$ can be obtained as
\begin{align}
{\cal M}=-\sum_{n=-\infty}^{\infty}\bigg[
&K_{{\cal M}}\int_0^\infty dx\,\frac{e^{-a_{{\cal M}} x^2}\cos(\beta_{{\cal M}}x)}{\sqrt{\cosh\chi_{{\cal M},n}^- -\cosh{x}}}\nonumber\\
&-\zeta K_{{\cal M}}\int_0^\infty dx\,\frac{e^{-a_{{\cal M}} x^2}\cos(\beta_{{\cal M}}x)}{\sqrt{\cosh\chi_{{\cal M},n}^+ -\cosh{x}}}\bigg],
\label{eq:Xsingle}
\end{align}
where
\begin{align}
a_{{\cal M}}&=a, \qquad \chi_{{\cal M},n}^\pm=\chi_{{AB},n}^\pm, \nonumber\\
\beta_{{\cal M}}&=\frac{\gamma_A\gamma_B[(\gamma_A-\gamma_B)\Omega_A+\gamma_A\Delta\Omega]}
{\gamma_A^2+\gamma_B^2}\frac{\ell^2}{r_h},\nonumber\\
K_{{\cal M}}&=\frac{\lambda^2\sigma}{2\sqrt\pi}
\sqrt{\frac{\gamma_A\gamma_B}{\gamma_A^2+\gamma_B^2}}
\exp\!\left[-\frac{\sigma^2\left[(\gamma_A+\gamma_B)\Omega_A+\gamma_B\Delta\Omega\right]^2}
{2(\gamma_A^2+\gamma_B^2)}\right].
\label{eq:Xparameters}
\end{align}
Note that when the energy gap difference is zero, i.e., $\Delta\Omega=0$, the matrix elements given in Eqs.~\eqref{eq:Csingle}, \eqref{eq:PDsingle}, and \eqref{eq:Xsingle} reduce to those for the equal-gap detector in BTZ spacetime~\cite{Henderson2018CQG,Bueley2022}. Substituting these expressions into Eq.~\eqref{eq:detectorstate} yields the X state, which is used to evaluate the quantum steering in Sec.~\ref{sec:steering}. One can easily find that for unequal energy gaps, the influence of the energy gap difference on quantum steering is significant and cannot be ignored.

\section{Directional Quantum Steering Harvested near a BTZ Black Hole}
\label{sec:results}

\begin{figure*}[t]
    \centering

    \includegraphics[width=0.325\textwidth]{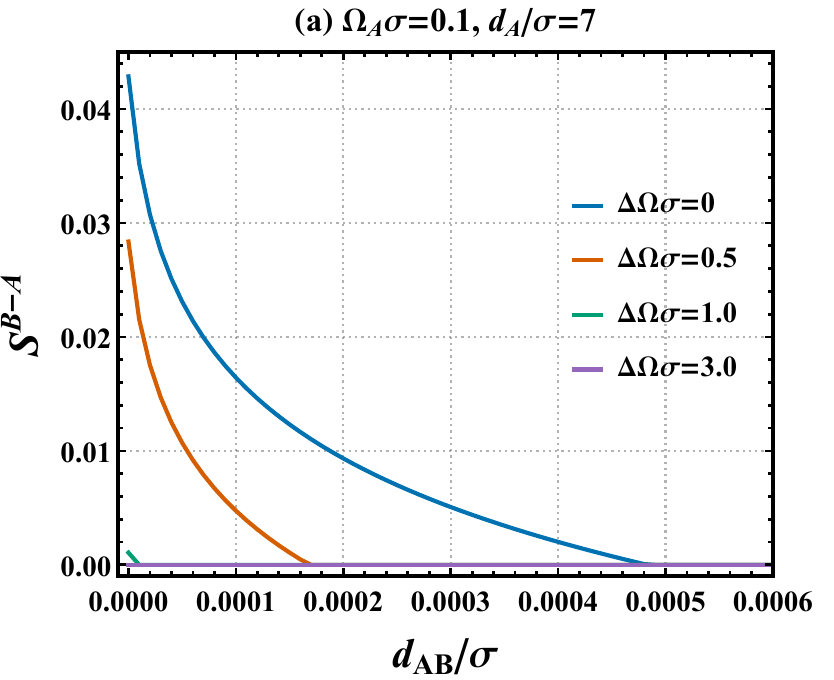}
    \hfill
    \includegraphics[width=0.325\textwidth]{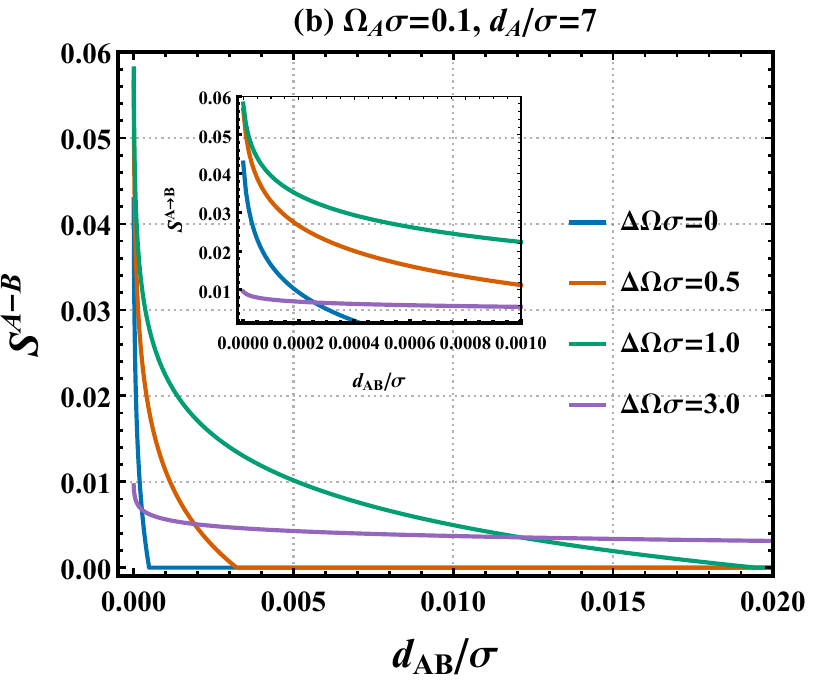}
    \hfill
    \includegraphics[width=0.325\textwidth]{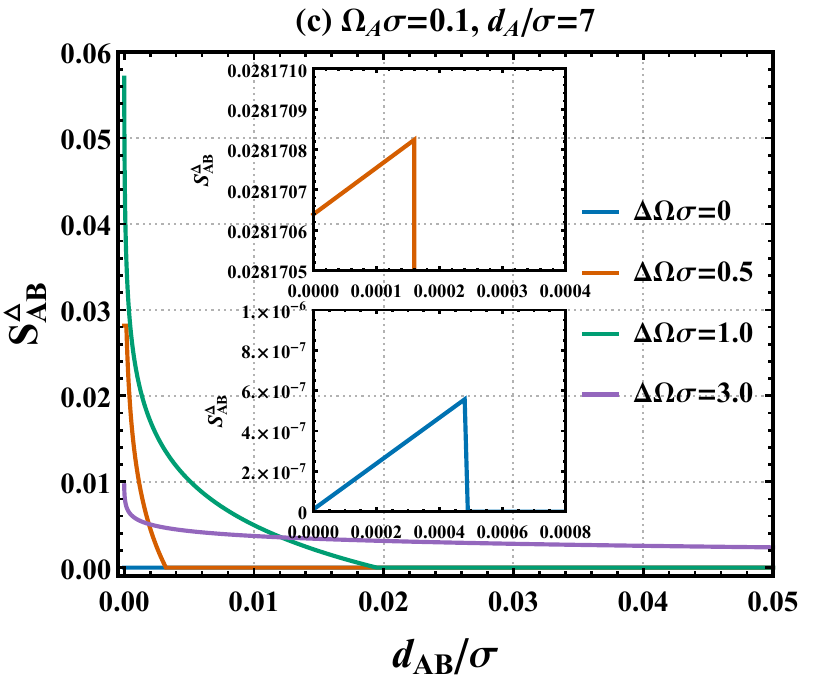}

    \caption{
    Quantum steering (a) $S^{B\to A}$, (b) $S^{A\to B}$,
    and (c) steering asymmetry $S_{AB}^{\Delta}$, as functions of the
    detector separation $d_{AB}/\sigma$
    for different energy gap differences
    $\Delta\Omega\sigma=(0,\,0.5,\,1,\,3.0)$,
    with $\Omega_A\sigma=0.1$ and $d_A/\sigma=7$.  
    }

    \label{fig:steering_dAB}
\end{figure*}

\begin{figure*}[t]
    \centering

    \includegraphics[width=0.325\textwidth]{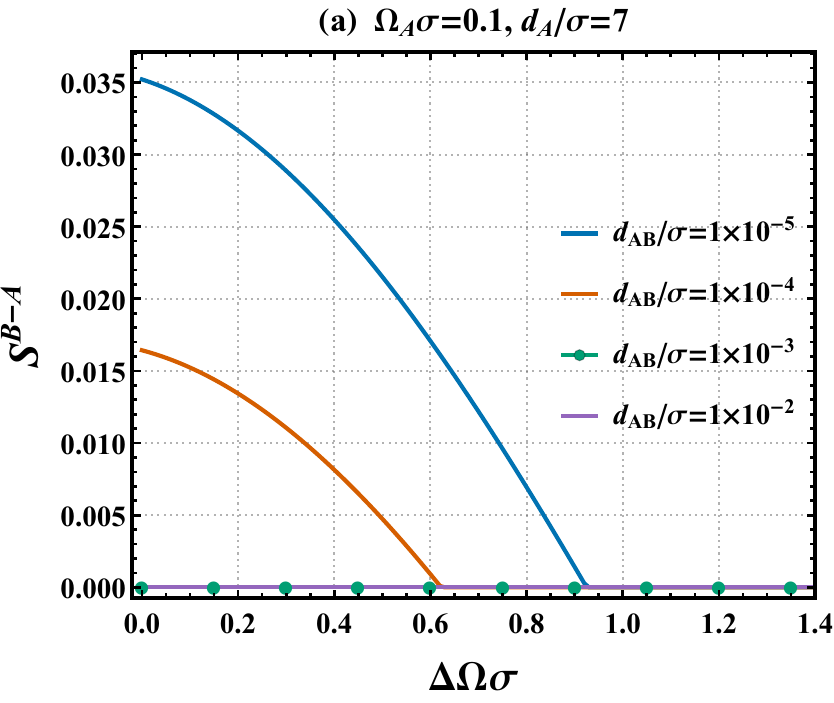}
    \hfill
    \includegraphics[width=0.325\textwidth]{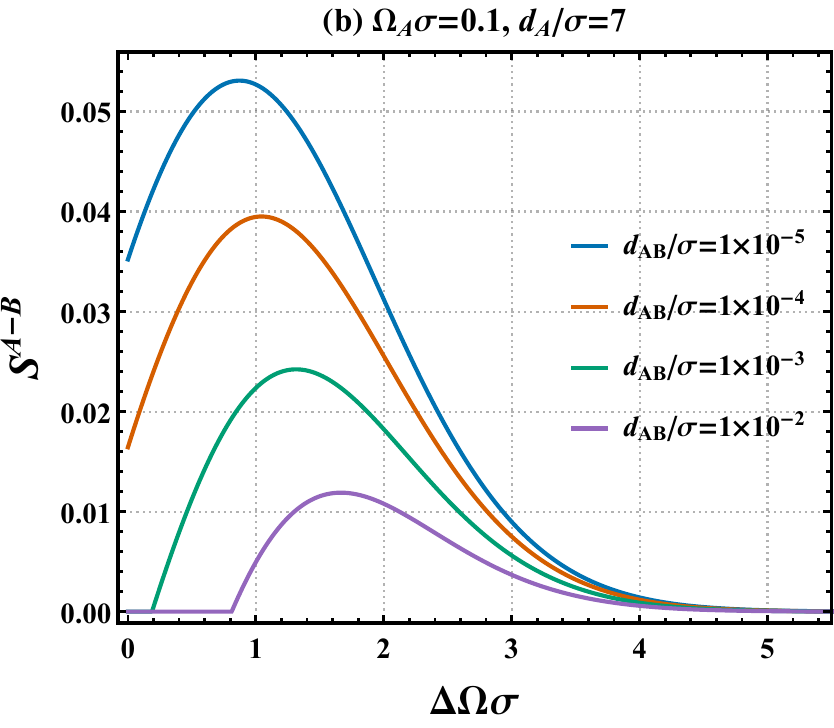}
    \hfill
    \includegraphics[width=0.325\textwidth]{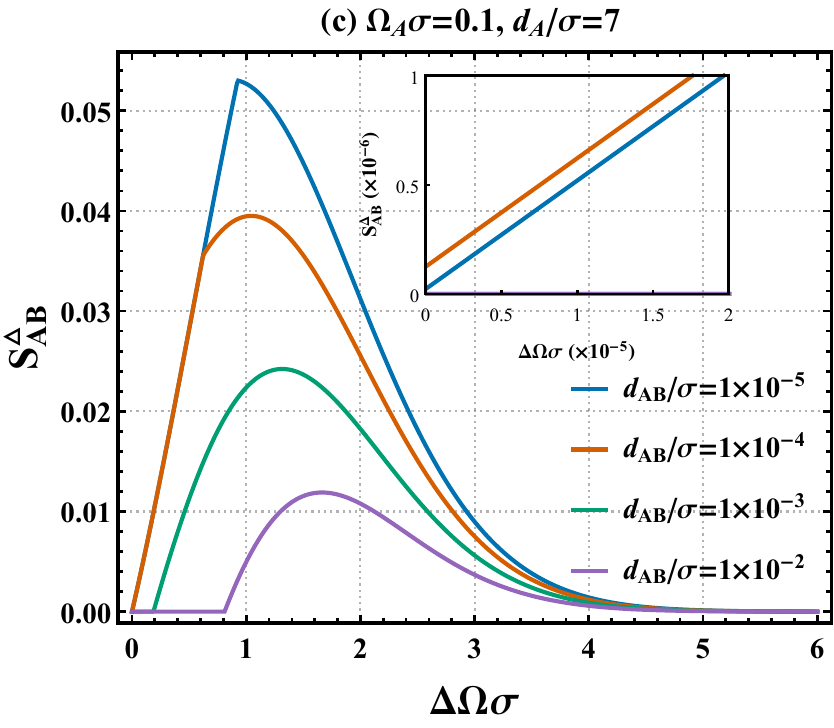}

    \caption{
    Quantum steering (a) $S^{B\to A}$, (b) $S^{A\to B}$,
    and (c) steering asymmetry $S_{AB}^{\Delta}$, as functions
of the energy gap difference $\Delta\Omega\sigma$ for
different values of the detector separation 
$d_{AB}/\sigma=(1\times10^{-5},\,1\times10^{-4},\,1\times10^{-3},\,1\times10^{-2})$,
    with $\Omega_A\sigma=0.1$ and $d_A/\sigma=7$.  
    }

    \label{fig:steering_dAB_Omega}
\end{figure*}

\begin{figure*}[t]

\centering

    \includegraphics[width=0.325\textwidth]{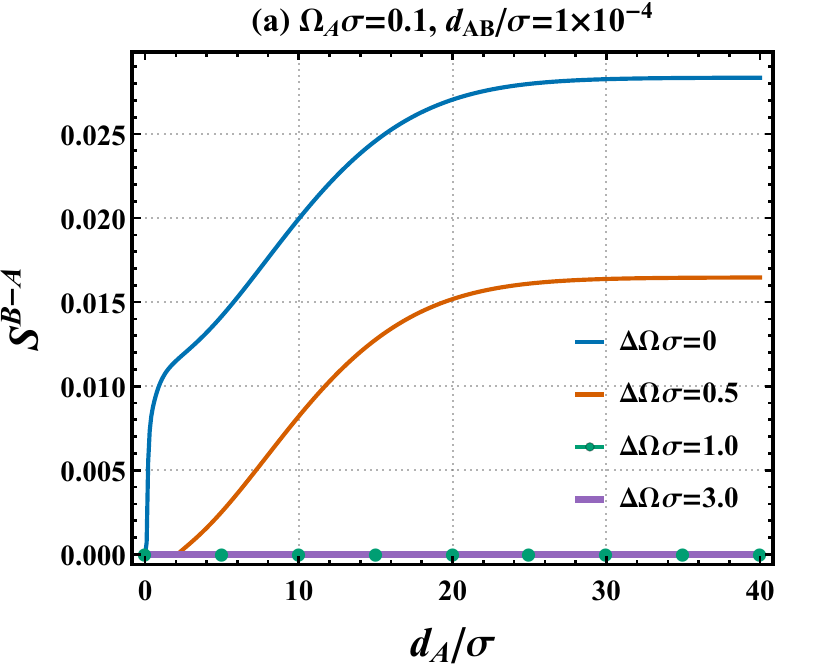}
    \hfill
    \includegraphics[width=0.325\textwidth]{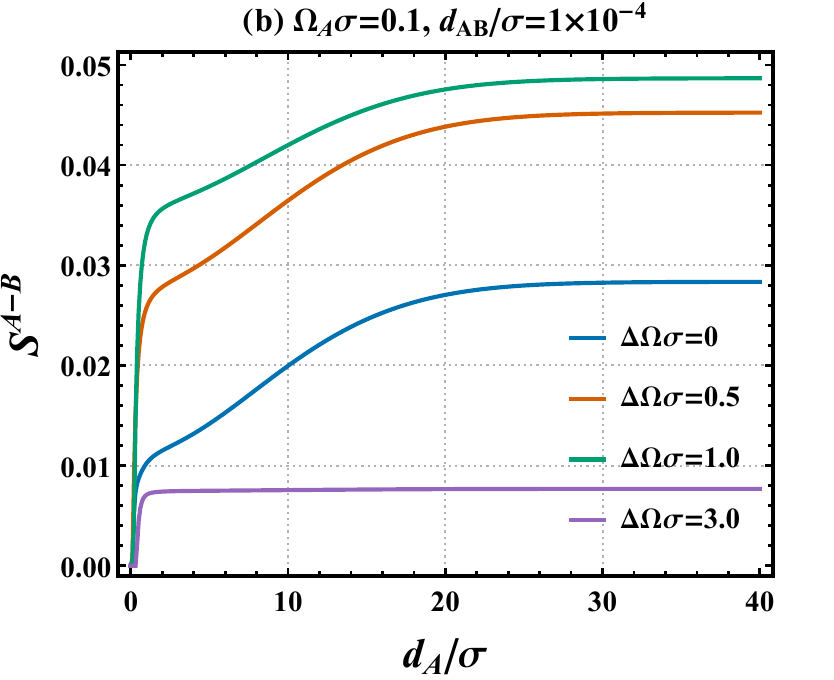}
    \hfill
    \includegraphics[width=0.325\textwidth]{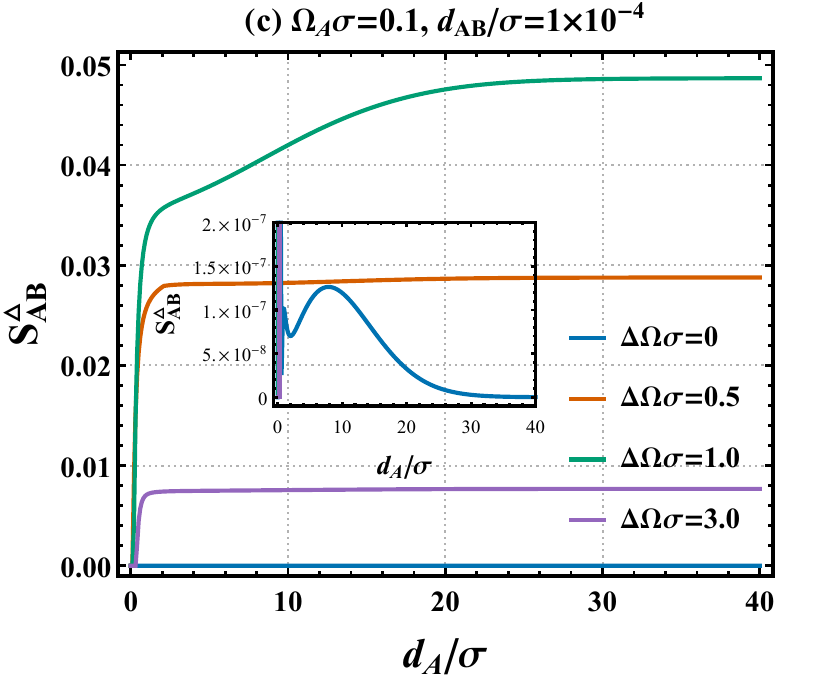}

    \caption{ Quantum steering (a) \(S^{B\to A}\), (b) \(S^{A\to B}\), and (c) steering asymmetry \(S_{AB}^{\Delta}\), as functions of the Alice's proper distance from the horizon \(d_A/\sigma\) for different energy gap differences \(\Delta\Omega\sigma=(0,\,0.5,\,1,3.0)\). The other parameters are fixed at \(\Omega_A\sigma=0.1\) and \(d_{AB}/\sigma=1\times10^{-4}\).
    }
    \label{fig:steering_dA}
\end{figure*}

We now examine steering harvesting for two non-identical detectors with different energy gaps near a BTZ black hole.  
Substituting
Eq.~\eqref{eq:detectorstate} into Eqs.~\eqref{eq:SBA} and \eqref{eq:SAB}
gives
\begin{align}
S^{B \to A} = \max\Bigg\{ &0,\, |{\cal M}| - \sqrt{\frac{1 + \sqrt{3}}{2}\,P_{A}P_{B}
   + \frac{1}{2}P_{A} - \frac{1}{2}P_{A}^{2}},\nonumber\\
&|C| - \sqrt{\frac{1 - \sqrt{3}}{2}\,P_{A}P_{B}
   + \frac{1}{2}P_{A} - \frac{1}{2}P_{A}^{2}} \Bigg\},
   \label{eq:SBA-IV}
\end{align}
\begin{align}
S^{A \to B} = \max\Biggl\{& 0,\, |{\cal M}| - \sqrt{\frac{1 + \sqrt{3}}{2}\,P_{A}P_{B}
   + \frac{1}{2}P_{B} - \frac{1}{2}P_{B}^{2}},\nonumber\\
&|C| - \sqrt{\frac{1 - \sqrt{3}}{2}\,P_{A}P_{B}
   + \frac{1}{2}P_{B} - \frac{1}{2}P_{B}^{2}} \Biggr\}.
   \label{eq:SAB-IV}
\end{align}
Note that the steerability values in Eqs.~\eqref{eq:SBA-IV} and \eqref{eq:SAB-IV} need not be equal, reflecting the intrinsic directional nature of quantum steering. This directional imbalance is quantified by the steering asymmetry, defined as
\begin{equation}
S^{\Delta}_{AB} = S^{A \to B}- S^{B \to A}.
\label{eq:SDelta}
\end{equation}
A nonvanishing value of $S_{AB}^{\Delta}$ indicates an asymmetry between the two steering directions, meaning that the steering ability of Alice to Bob differs from that of Bob to Alice. Specifically, $S_{AB}^{\Delta}=0$ corresponds to symmetric steering, while $S_{AB}^{\Delta}\neq 0$ indicates directional bias. In the present setup,
this asymmetry arises from the combined effects of unequal local excitation probabilities ($P_A\neq P_B$) and nonlocal field correlations between the two detectors. Both contributions depend on the trajectories and energy gaps of the detectors, and their interplay determines the directional imbalance in steerability. Moreover, the energy-gap difference provides an additional control parameter for the directional asymmetry, as illustrated schematically in Fig.~\ref{fig1}. In the following, we are interested in investigating how the detector separation, radial position, energy gap, and energy gap difference affect the strength and asymmetry of the harvested steerability, as well as the parameter regimes in which steerability is detected in one or both directions, with particular emphasis on the role of detector non-identicality.

We first examine two limiting regimes of the detector separation $d_{AB}/\sigma$ [seen in Fig.~\ref{fig:steering_dAB}]. In the large-separation limit, $d_{AB}/\sigma\to\infty$, the nonlocal correlations encoded in Eqs.~\eqref{eq:Csingle} and \eqref{eq:Xsingle} vanish, i.e., $C\to0$ and $\mathcal{M}\to0$. Consequently, the two steering quantities vanish, i.e., $S^{A\to B}\to0$ and $S^{B\to A}\to0$, together with the steering asymmetry $S_{AB}^{\Delta}\to0$, indicating the absence of detectable steering in either direction. In the opposite limit, $d_{AB}/\sigma\to0$, the two detectors experience the same gravitational redshift. For identical detectors ($\Delta\Omega=0$), their local excitation probabilities coincide, $P_A=P_B$, leading to $S^{A\to B}=S^{B\to A}$ and therefore $S_{AB}^{\Delta}=0$. By contrast, for non-identical detectors ($\Delta\Omega\neq0$), the different energy gaps generally result in unequal local excitation probabilities, i.e., $P_A\neq P_B$, even under identical gravitational redshift. This imbalance, together with the nonlocal field correlations, can give rise to a finite steering asymmetry. We now turn to the behavior of directional quantum steering at finite detector separations.

Figure~\ref{fig:steering_dAB} shows the harvested directional steering $S^{B\to A}$ and $S^{A\to B}$, together with the steering asymmetry $S_{AB}^{\Delta}$, as functions of $d_{AB}/\sigma$ for different values of $\Delta\Omega\sigma$, with $\Omega_A\sigma=0.1$ and $d_A/\sigma=7$. As shown in Figs.~\ref{fig:steering_dAB}(a) and (b),
both $S^{A\to B}$ and $S^{B\to A}$ decrease with increasing
detector separation and eventually vanish. For clarity, we restrict the plotted range to relatively small detector separations. In particular, the energy gap difference affects not only
the amount of quantum steering harvested but also the
range of harvesting-achievable separation. From Fig.~\ref{fig:steering_dAB}(a), we find that increasing the energy gap difference persistently reduces the steerability $S^{B\to A}$ and narrows its harvesting-achievable range. This indicates that non-identical detectors generally exhibit weaker steering from $B$ to $A$ than identical detectors. In contrast, Fig.~\ref{fig:steering_dAB}(b) shows that an appropriate energy gap difference can improve the steerability $S^{A\to B}$. Moreover, the energy gap difference can increase the harvesting-achievable range of quantum steering $S^{A\to B}$. These results demonstrate the direction-selective influence of the energy gap difference on quantum steering harvesting and reveal an additional mechanism for controlling directional steering beyond the gravitationally induced effects studied for identical detectors.
Finally, Fig.~\ref{fig:steering_dAB}(c) illustrates the dependence of the steering asymmetry on detector separation. For a small energy gap difference, the steering in both directions is nonzero, and the steering asymmetry exhibits a nonmonotonic behavior, initially increasing and then decreasing with increasing detector separation.
This behavior reflects the combined influence of unequal local detector responses and separation-dependent field correlations. At fixed Alice's position, increasing the detector separation leaves $P_A$ unchanged but modifies $P_B$ and nonlocal field correlations.
Since the steering in two directions shares these nonlocal field correlations but involves different local excitation terms in their
thresholds, they respond differently to the changing separation. The asymmetry initially increases as the difference between the two steering quantities grows, and subsequently decreases as the harvested steering is suppressed at larger separations. 
In addition, for larger energy gap differences, the asymmetry decreases monotonically with increasing separation. This behavior can be attributed to the strong suppression of $S^{B\to A}$, such that $S_{AB}^{\Delta}\to S^{A\to B}$. This indicates that a large energy gap difference can strongly suppress the steering ability of $B$ to $A$, leaving the opposite direction dominant.

To examine how the harvesting of quantum steering by two non-identical detectors depends on their energy gap difference at different detector separations, we present the steering behavior as a function of
this difference in Fig.~\ref{fig:steering_dAB_Omega}. Here, we fix $\Omega_A\sigma=0.1$ and $d_A/\sigma=7$. We can see from Fig.~\ref{fig:steering_dAB_Omega}(a) that $S^{B\to A}$ decreases monotonically with increasing $\Delta\Omega\sigma$ and eventually vanishes, which means that the difference consistently suppresses the steering ability of $B$ to $A$. Moreover, increasing detector separation further narrows the harvesting-achievable range of quantum steering $S^{B\to A}$.
In contrast, Fig.~\ref{fig:steering_dAB_Omega}(b) shows a nonmonotonic dependence of $S^{A\to B}$ on $\Delta\Omega\sigma$. This behavior indicates the existence of an optimal energy gap difference that maximizes the steering ability of $A$ to $B$. It is worth noting that
for larger separations, $S^{A\to B}$ exhibits a ``sudden birth" as $\Delta\Omega\sigma$ increases, followed by an enhancement to a maximum and a subsequent ``sudden death". This demonstrates that an appropriate energy gap difference can activate detectable quantum steering. Finally, Fig.~\ref{fig:steering_dAB_Omega}(c) shows that the steering asymmetry also exhibits a nonmonotonic dependence on $\Delta\Omega\sigma$, reaching a maximum before eventually vanishing. This indicates that there exists an optimal energy gap difference which can enhance the asymmetry of quantum steering harvested from the field. Note that for larger detector separations, the steerability $S^{B\to A}$ is negligible, giving $S_{AB}^{\Delta}\to S^{A\to B}$. Thus, the steering asymmetry follows the behavior of $S^{A\to B}$. These results demonstrate that the energy gap difference provides an effective means of controlling the steering in two directions.

\begin{figure*}[t]
    \centering

    \includegraphics[width=0.325\textwidth]{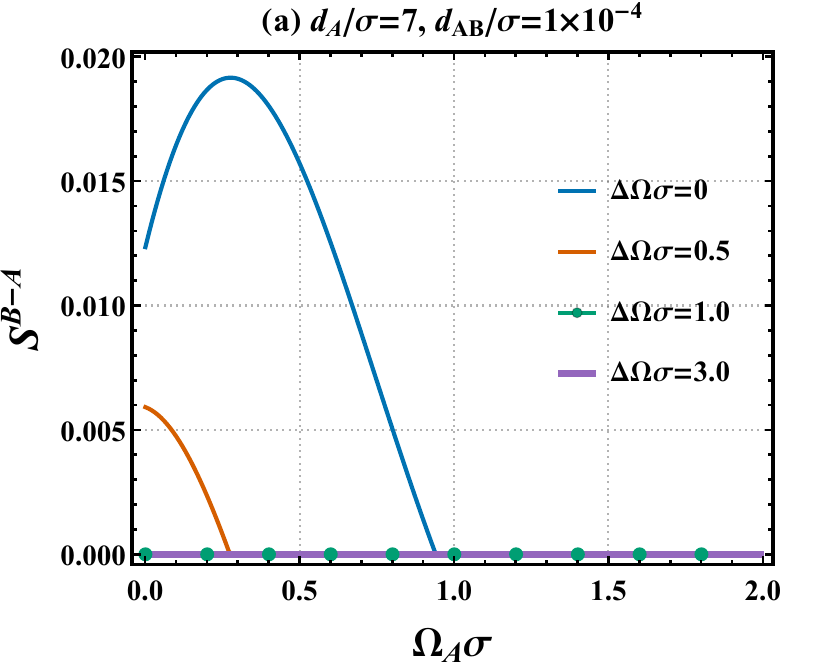}
    \hfill
    \includegraphics[width=0.325\textwidth]{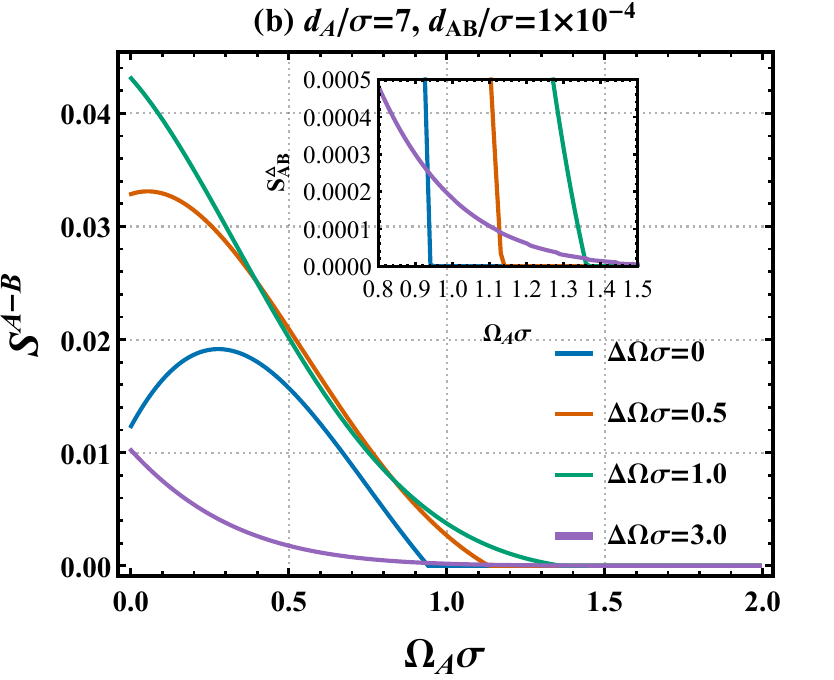}
    \hfill
    \includegraphics[width=0.325\textwidth]{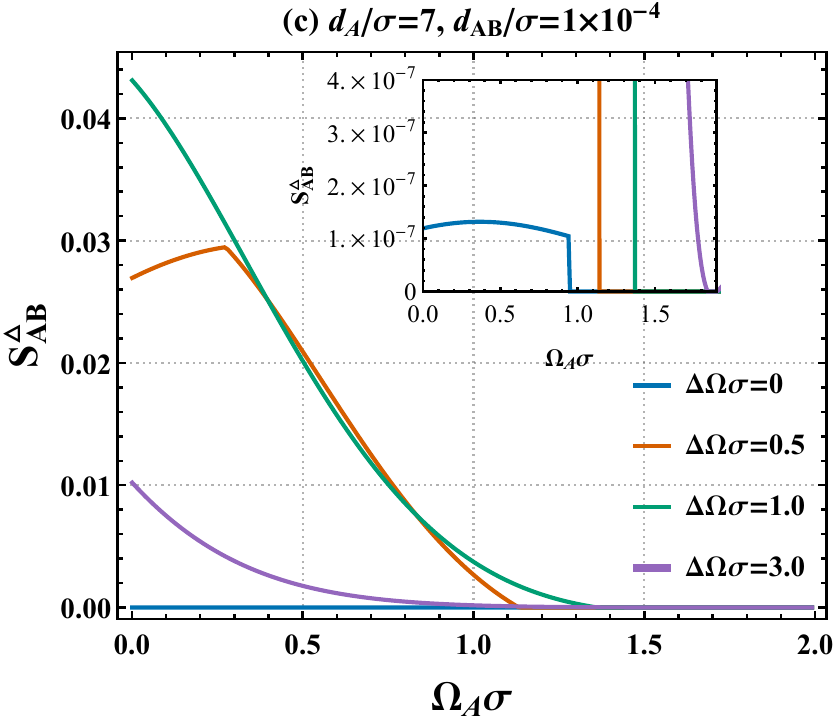}

    \caption{
    Quantum steering (a) $S^{B\rightarrow A}$,
    (b) $S^{A\rightarrow B}$, and
    (c) the steering asymmetry $S_{AB}^{\Delta}$
    as functions of the energy gap of Alice
    $\Omega_A\sigma$ for different energy gap differences
    $\Delta\Omega\sigma=0,\,0.5,\,1.0,$ and $3.0$.
    The detector parameters are fixed at
    $d_A/\sigma=7$ and
    $d_{AB}/\sigma=1\times10^{-4}$.
    }
    \label{fig:steering_OmegaA}
\end{figure*}

\begin{figure*}[t]
    \centering

    \includegraphics[width=0.325\textwidth]{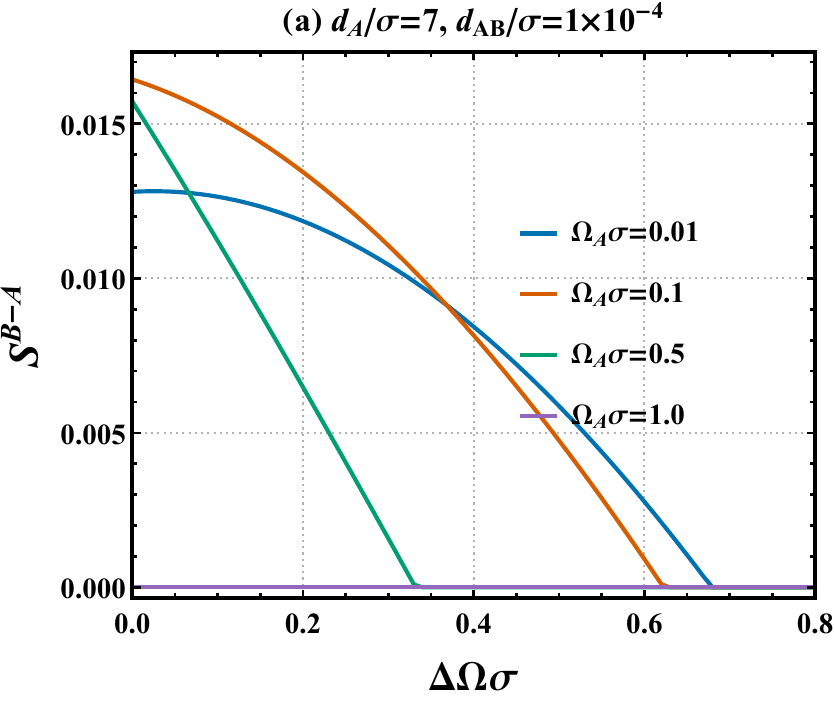}
    \hfill
    \includegraphics[width=0.325\textwidth]{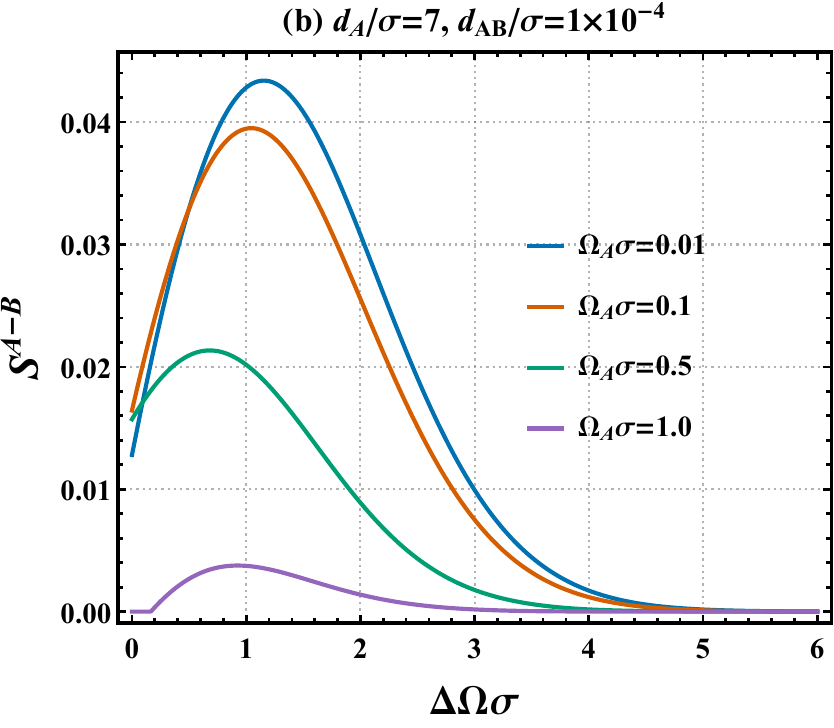}
    \hfill
    \includegraphics[width=0.325\textwidth]{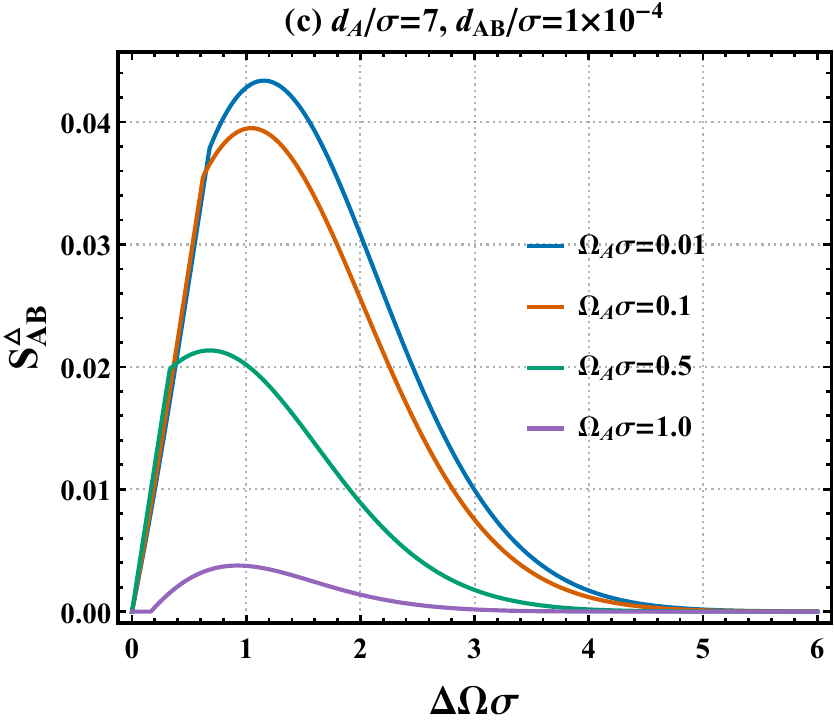}
    \caption{Quantum steering (a) $S^{B\to A}$, (b) $S^{A\to B}$,
and (c) steering asymmetry $S_{AB}^{\Delta}$ as functions
of the energy gap difference $\Delta\Omega\sigma$ for
different values of the energy gap of detector A,
$\Omega_A\sigma=0.01$, $0.1$, $0.5$, and $1.0$.
The detector parameters are fixed at
$d_A/\sigma=7$ and $d_{AB}/\sigma=1\times10^{-4}$.
    }
    \label{fig:steering_DeltaOmega}
\end{figure*}

In Fig.~\ref{fig:steering_dA}, we plot the $S^{B\to A}$ and $S^{A\to B}$, and the steering asymmetry $S_{AB}^{\Delta}$, as functions of Alice's proper distance from the horizon $d_A/\sigma$ for different energy-gap differences $\Delta\Omega\sigma$, with $\Omega_A\sigma=0.1$ and $d_{AB}/\sigma=1\times10^{-4}$. Figures~\ref{fig:steering_dA}(a) and (b) show that as Alice approaches the horizon, i.e., $d_A/\sigma\to0$, the local Hawking temperature increases sharply, enhancing thermal noise and suppressing steering harvesting in both directions. 
In addition, as Alice moves away from the horizon, the harvested steering generally increases and approaches an asymptotic value. This behavior can be attributed to the gradual suppression of Hawking-induced thermal noise, which otherwise degrades the detector-field correlations and inhibits steering extraction in the near-horizon region. The asymptotic behavior can be understood from the fact that, as $d_A/\sigma\to\infty$, the local Hawking temperatures experienced by both detectors vanish, $T_A=T_H/\gamma_A\to0$ and $T_B=T_H/\gamma_B\to0$. Consequently, the detector dynamics approaches the zero-temperature regime, and the quantum steering in two directions converges to their corresponding asymptotic values as follows:
\begin{equation}
S^{A\to B}\to S_{T=0}^{A\to B},
\qquad
S^{B\to A}\to S_{T=0}^{B\to A}.
\end{equation}
Thus, sufficiently far from the horizon, the Hawking-induced thermal suppression becomes negligible, and the residual steering is determined by the detector-field correlations in the zero-temperature limit. More importantly, Figs.~\ref{fig:steering_dA}(a) and (b) reveal that the energy gap difference has distinct effects on the two steering quantities in the asymptotic zero-temperature regime. Specifically, increasing $\Delta\Omega\sigma$ progressively suppresses $S_{T=0}^{B\to A}$, while $S_{T=0}^{A\to B}$ initially increases and then decreases. This shows that the energy gap difference can selectively suppress or enhance one directional steering. 
Furthermore, Fig.~\ref{fig:steering_dA}(c) shows that,
for identical detectors ($\Delta\Omega=0$), the steering
asymmetry exhibits a weak nonmonotonic dependence on
$d_A/\sigma$ and vanishes asymptotically.
As the detectors move away from the horizon, both
local KMS temperatures approach zero. As shown in
Appendix~\ref{app:asymptotic_response}, the excitation
probabilities of identical detectors approach the same nonzero asymptotic value, i.e., $P_A-P_B\to0$. Therefore, the two steering
quantities approach the same value, resulting in
$S_{AB}^{\Delta}\to0$. The disappearance of the asymmetry
thus reflects the convergence of the local detector
responses. However, for non-identical detectors, a finite asymmetry
can persist in the zero-temperature limit for suitable energy gap differences. This persistence arises from the unequal detector energy gaps, which give rise to different local responses and, together with the nonlocal field correlations, maintain a directional imbalance in the harvested steering. When $S^{B\to A}$ is strongly suppressed while $S^{A\to B}$ remains finite, the asymmetry is predominantly determined
by the steering from Alice to Bob. Sufficiently large energy gap
differences suppress both directions, and the asymmetry
approaches zero. Thus, suitable energy gap differences
can sustain directional steering asymmetry even as
the local KMS temperatures vanish.

Figure~\ref{fig:steering_OmegaA} shows $S^{B\to A}$, $S^{A\to B}$ and $S_{AB}^{\Delta}$ as functions of $\Omega_A\sigma$ for different energy gap differences, with $d_A/\sigma=7$ and $d_{AB}/\sigma=10^{-4}$. In Figs.~\ref{fig:steering_OmegaA}(a) and (b), we find that for small energy gap differences, the steering in both directions initially increases and then decreases to zero. Increasing the energy gap difference suppresses $S^{B\to A}$ and shifts its sudden-death threshold toward smaller $\Omega_A\sigma$. By contrast, a suitable energy gap difference improves $S^{A\to B}$ at small $\Omega_A\sigma$ and extends its harvesting-achievable range. This shows that maximizing the magnitude of steering and extending this range do not necessarily require the same energy gap difference. Moreover, Fig.~\ref{fig:steering_OmegaA}(c) shows a small asymmetry for equal gap detectors and a pronounced directional imbalance for suitable unequal gaps. When the steering from Bob to Alice is negligible, $S_{AB}^{\Delta}\simeq S^{A\to B}$. Further increasing
the energy gap difference eventually suppresses the steering from Alice to Bob as well, reducing the asymmetry.

Similarly, to further investigate the role of the energy gap difference in quantum steering, we plot $S^{B\to A}$, $S^{A\to B}$, and the steering asymmetry $S_{AB}^{\Delta}$ as functions of $\Delta\Omega\sigma$ for different values of $\Omega_A\sigma$, with fixed $d_A/\sigma=7$ and $d_{AB}/\sigma=1\times10^{-4}$, as shown in Fig.~\ref{fig:steering_DeltaOmega}. Figure~\ref{fig:steering_DeltaOmega}(a) shows that $S^{B\to A}$ decreases monotonically with increasing $\Delta\Omega\sigma$ and eventually vanishes. In contrast, Fig.~\ref{fig:steering_DeltaOmega}(b) shows a nonmonotonic dependence of $S^{A\to B}$ on $\Delta\Omega\sigma$. That is, the steering initially increases, reaches a maximum, and subsequently decreases to zero. This indicates that an appropriate energy gap difference can improve the steering from $A$ to $B$ relative to the identical-detector case. Remarkably, for larger values of $\Omega_A\sigma$, an initially vanishing
$S^{A\to B}$ undergoes ``sudden birth'', grows to a
maximum, and subsequently exhibits ``sudden death''. Thus, an appropriate energy gap difference can activate the steering from Alice to Bob in parameter regimes where the identical detectors yield a vanishing value.  
The asymmetry in Fig.~\ref{fig:steering_DeltaOmega}(c) also reaches an intermediate maximum, whose magnitude decreases as $\Omega_A\sigma$
increases. Together, Figs.~\ref{fig:steering_OmegaA}
and \ref{fig:steering_DeltaOmega} show that the energy gap difference controls both the harvesting-achievable range and the directional imbalance of the harvested steering, with the achievable enhancement depending on Alice's energy gap.

\section{Conclusions}
\label{sec:conclusions}
We have investigated quantum steering harvesting and its directional asymmetry between two non-identical Unruh-DeWitt detectors outside a standard BTZ black hole. The detectors have unequal energy gaps
and interact locally with a conformally coupled massless scalar field in the Hartle-Hawking state.
Our results reveal three main physical features.
\textbf{(i) Sudden death and birth of quantum steering:}
Increasing the detector separation suppresses steering in both directions and eventually leads to sudden death. The quantum steering also vanishes at sufficiently large detector energy gaps. However, an appropriate energy gap difference can induce the sudden birth of $A\to B$ steering in configurations where equal-gap detectors cannot harvest steering in this direction. Thus, unequal detector gaps extend the parameter range over which $A\to B$ steering can be harvested.
\textbf{(ii) Direction-dependent control of quantum steering:}
The energy gap difference affects the two steering directions differently. Increasing it generally suppresses the $B\to A$ steering, while the $A\to B$ steering exhibits a nonmonotonic dependence, reaching a maximum at an optimal energy gap difference. A suitable
difference also extends the range of detector separations over which $A\to B$ steering can be harvested, while narrowing the corresponding range for $B\to A$ steering. The steering asymmetry also reaches a maximum at an appropriate energy gap difference. Therefore, non-identical detectors provide a means of selectively controlling the strength, range, and asymmetry of harvested steering.
\textbf{(iii) Interplay between gravitational thermal effects and the energy gap difference:}
The near-horizon thermal environment strongly suppresses steering harvesting in both directions. As the detectors move away from the horizon, both local KMS temperatures tend to zero, and $S^{A\to B}$ and $S^{B\to A}$ approach their respective asymptotic values. For detectors with equal gaps, the local excitation probabilities converge,
$P_A-P_B\to0$, and the steering asymmetry vanishes. For suitable unequal gaps, distinct local detector responses sustain a finite asymmetry even in this zero-temperature limit. However, sufficiently large energy gap differences suppress both the $A\to B$ and the $B\to A$ steering, causing the asymmetry to disappear. Thus, the asymptotic directional imbalance depends on the detector energy gaps and cannot be attributed solely to local thermal effects.

These findings establish the energy gap difference as an internal control parameter for directional quantum steering harvesting in curved spacetime. Its influence remains relevant even as the local
thermal effects become negligible. Future work could examine whether similar behavior persists in rotating BTZ black holes and other curved
spacetimes. Multipartite detector systems and alternative field boundary conditions would provide further settings for exploring the
combined influence of detector properties and spacetime geometry on harvested quantum correlations.

\section*{Declaration of competing interest}
No conflict of interest exists in the submission of this manuscript.

\begin{acknowledgments}
This work is supported by the National Natural Science Foundation of China (Grant Nos. 12575056 and 12205133), the Second Batch of Self-Funded Science and Technology Development Projects in Liupanshui (Grant No. 52020-0-2-05), the Liupanshui Science and Technology Development Project (Grant No. 52020-2024-PT-01), and the Special Fund for Basic Scientific Research of Provincial Universities in Liaoning (Grant No. LS2024Q002).
\end{acknowledgments}

\section*{Data availability}
No data was used for the research described in the article.

\appendix
\section{Asymptotic local detector response}
\label{app:asymptotic_response}

We consider the limit $d_A\to\infty$ at fixed $d_{AB}$ and define
\begin{equation}
\kappa_D:=\frac{r_h}{\ell^2\gamma_D}=2\pi T_D.
\end{equation}
Since the local Hawking temperatures experienced by both detectors vanish, i.e., $T_D\to 0$, we have $\kappa_D\to0$.
The parameters entering Eq.~\eqref{eq:PDsingle}
can be written as
\begin{equation}
a_D=\frac{1}{4\sigma^2\kappa_D^2},
\qquad
\beta_D=\frac{\Omega_D}{\kappa_D}.
\end{equation}

First, we can obtain the first term in Eq.~\eqref{eq:PDsingle} has
the limit
\begin{equation}
\frac{\lambda^2\sigma^2}{2}
\int_{\mathbb R}dx\,
\frac{e^{-\sigma^2(x-\Omega_D)^2}}
{e^{x/T_D}+1}
\longrightarrow
\frac{\lambda^2\sigma\sqrt{\pi}}{4}
\operatorname{erfc}(\Omega_D\sigma),
\end{equation}
since the Fermi factor approaches $\Theta(-x)$
as $T_D\to0$.
For the remaining terms, set $x=\kappa_D u$.
Using $r_D^2=r_h^2+\ell^2\gamma_D^2$, we obtain
\begin{equation}
\cosh\chi_{D,n}^{\pm}
=c_n+\ell^2\kappa_D^2(c_n\pm1),
\qquad
c_n:=\cosh\!\left(\frac{2\pi n r_h}{\ell}\right).
\end{equation}
For $n=0$, this gives
$\cosh\chi_{D,0}^{+}=1+2\ell^2\kappa_D^2$, and hence
\begin{equation}
\frac{\kappa_D}
{\sqrt{\cosh\chi_{D,0}^{+}
-\cosh(\kappa_D u)}}
\longrightarrow
\frac{\sqrt{2}}
{\sqrt{4\ell^2-(u-i0^+)^2}}.
\end{equation}
For $n\geq1$, $c_n>1$. After the same change in
variables, each contribution to nonzero images carries
a factor $\kappa_D$ and vanishes in the limit.
The Gaussian switching suppresses the branch points
that recede to large $u$, while the exponential
growth of $c_n$ ensures convergence of the image sum.
Combining these contributions yields
\begin{equation}
P_D\longrightarrow
P_\infty(\Omega_D),
\end{equation}
where
\begin{equation}
\begin{aligned}
P_\infty(\Omega)={}&
\frac{\lambda^2\sigma\sqrt{\pi}}{4}
\operatorname{erfc}(\Omega\sigma)\\
&-\frac{\zeta\lambda^2\sigma}{2\sqrt{\pi}}
\operatorname{Re}\int_0^\infty du\,
\frac{e^{-u^2/(4\sigma^2)-i\Omega u}}
{\sqrt{4\ell^2-(u-i0^+)^2}}.
\end{aligned}
\end{equation}
This limit is independent of the detector position
but retains its dependence on the energy gap,
switching width, coupling strength, AdS radius,
and boundary condition. It is generally nonzero
for finite-time switching.

Note that for equal gaps, $\Omega_A=\Omega_B=\Omega$, we have
\begin{equation}
P_A,P_B\longrightarrow P_\infty(\Omega),
\qquad P_A-P_B\longrightarrow0.
\end{equation}
The difference between the local terms entering
the two steering thresholds consequently satisfies
\begin{equation}
\frac{P_A-P_A^2}{2}
-\frac{P_B-P_B^2}{2}
=\frac{1}{2}(P_A-P_B)(1-P_A-P_B)
\longrightarrow0.
\end{equation}
Since the remaining correlation terms are shared
by the two directions, the steering expressions
become equal asymptotically, implying
$S_{AB}^{\Delta}\to0$.

\end{document}